\documentclass[lettersize,journal]{IEEEtran}

\usepackage{amsmath}
\usepackage{amssymb}
\usepackage{amsthm}
\usepackage{mathtools}
\usepackage{graphicx}
\usepackage{booktabs}
\usepackage{array}
\usepackage{xcolor}
\usepackage{algorithm}
\usepackage{algpseudocode}
\usepackage[colorlinks=true, allcolors=blue]{hyperref}

\theoremstyle{definition}

\theoremstyle{remark}

\usepackage{xspace}

\usepackage{float}
\usepackage{placeins}

\usepackage{graphicx}
\usepackage{capt-of}

\begin{document}
\raggedbottom

\title{Eavesdropping on Federated RF Fingerprinting: Leaking Transmitter Presence from Model Updates}

\author{Anna Tong and Rajeev Sahay
\thanks{A.~Tong and R.~Sahay are with the Department of Electrical and Computer Engineering, University of California San Diego, San Diego, CA, 92093 USA. E-mail: \url{a9tong,r2sahay@ucsd.edu}.}
\thanks{This work was supported in part by the University of California, San Diego Academic Senate under grant RG116457 and in part by the National Science Foundation (NSF) under grant ECCS-2512912.}}

\maketitle

\begin{abstract}
Radio frequency (RF) fingerprinting is used to identify wireless transmitters based on unique characteristics found in their transmitted signals. When recordings are collected by multiple receivers, federated learning (FL) allows for the collaborative training of a classifier, without aggregating RF data from multiple receivers, by training local models at each receiver and periodically aggregating model parameters to a centralized location (e.g., a server). Although RF data is never sent off-device, the model parameters exchanged in FL may still reveal information about the raw RF data. 
In this work, we propose Bias Margin, where an adversarial eavesdropper intercepts model parameters and uses changes in the classifier's output-layer biases between FL aggregation rounds to identify the transmitters present at individual receivers. Bias Margin uses an adaptive threshold from the separation between negative bias changes without accessing the original RF recordings or individual training gradients. 
We evaluate our proposed method on two real-world datasets under multiple transmitter overlap settings between receivers. We show that our approach identifies transmitter presence more accurately and earlier than multiple state-of-the-art baselines, achieving cumulative F1-scores up to 0.973. This work reveals the need to secure model parameters, beyond mere obfuscations, before transmission in federated RF fingerprinting frameworks, particularly in sensitive civilian and military environments.

\end{abstract}


\section{Introduction}
\IEEEPARstart{R}{adio} frequency (RF) fingerprinting (RFF) is a method used to identify wireless transmitters based on unique characteristics found in their transmitted signals \cite{rff_survey_jagannath2022}. All transmitters, including devices manufactured using the same hardware design, output slightly different signals due to the imperfections in their internal components, such as oscillators and amplifiers, which can be used to distinguish one transmitter from another. RFF relies on identifying these subtle characteristics, and deep learning models, such as convolutional neural networks (CNNs), have made RFF feasible by learning these subtle differences directly from the in-phase and quadrature (I/Q) components of received signals \cite{oracle,dl_rff}. 

In many wireless networks, RF signals are collected by multiple receivers rather than on one central server. Each receiver may also service a different group of transmitters depending on its location and the devices that operate nearby. To perform traditional centralized RFF classification, the recordings collected by these receivers are transferred to a central server for training. However, this proves to be less practical when considering the case where the number of receivers and transmitters increases and the amount of RF data being collected grows in size as well, requiring the transmission of large data payloads. Federated learning (FL) alleviates this challenge by allowing receivers to collaboratively train an RFF classifier without sharing their original data at the edge devices \cite{dl_rff, RFF_FL, li2020flchallenges, kairouz2021advances}. Instead, each receiver trains a local version of the model using its own RF signals and sends the updated model parameters to a central server. The server then combines these parameters to update the shared model. 

FL was originally proposed as a privacy-preserving approach since it allows multiple clients (in the context of RFF, clients and receivers refer to the same thing) to collaboratively train a shared model without sending their local data to a central server \cite{fedavg}. However, FL alone does not guarantee the privacy of local data as model updates are capable of leaking information about private local data \cite{nasr2019privacy, leakage_collabrative_learning}. In the context of RFF, a passive eavesdropper merely observing these model updates between receivers and the server can obtain information about which transmitters are operating within its vicinity, and an adversary who learns this can identify, track, or impersonate the devices observed by each receiver. Although an intuitively simple solution to prevent an eavesdropper from recovering data leaked from model updates in an FL network is to encrypt the model parameters prior to transmission, tactical or low-power communications links cannot always handle encryption. Moreover, in a network where encryption is possible, an honest-but-curious server facilitating FL will have access to the model updates (even in an end-end encryption link since one end is the server itself) and can passively eavesdrop as well. 

One approach through which an adversary can obtain private data information is through a gradient inversion attack, which reconstructs training samples from the updated model parameters shared from a receiver during FL \cite{deepleakagegradients, geiping2020inverting, yin2021gradinversion, dimitrov2022fedavgleakage}. Although these attacks can reconstruct an approximation of the original data, the reconstructed samples are not exact reconstructions of the original inputs. This distinction between reconstructing an approximation rather than the exact input is especially important for RFF, where the features that distinguish one transmitter from another are subtle and arise from slight hardware imperfections. If a reconstructed RF signal does not capture these small variations, it may no longer contain enough information to identify the original transmitter. Consequently, even if an attacker reconstructs an approximation of an RF recording through gradient inversion, the transmitter's fingerprint may not survive the reconstruction, and its identity may remain hidden from the adversary.


In this work, we reveal that, even when gradient inversion attacks do not preserve RF fingerprints, federated RFF systems remain vulnerable to adversarial eavesdroppers. Specifically, we develop Bias Margin, which is a framework in which a passive adversarial eavesdropper determines the presence of the exact transmitters in each receiver's local dataset in an FL-based RFF network. Moreover, since the adversary is only interested in identifying the presence of a transmitter, the adversary does not need to recover the original RF waveform. Instead, the eavesdropper intercepts the updated model parameters transmitted from each receiver to the central server during FL-based RFF and analyzes the classifier's output-layer bias parameters to determine which transmitters are present in each client's local dataset. We show that these parameters are affected by the transmitter classes used during local training and, as a result, their changes leak information about which transmitters each local receiver trained on. Bias Margin allows the passive eavesdropper to operate undetected, requires no modification of any of the RF signals, and does not interfere with the training process. 

\textbf{Summary of Contributions:} Compared to related work in adversarial FL-based RFF (discussed in Sec. \ref{related_wrks}), we make the following contributions:
\begin{enumerate}
    \item \textbf{Transmitter leakage in FL-based RFF:}  We show that the model updates exchanged during FL-based RFF leak information about the transmitters serviced by each receiver.
    
    \item \textbf{Bias Margin Framework:} Based on our FL-based RFF leakage findings, we develop a framework for a passive eavesdropper that calculates an adaptive threshold from the classifier's output-layer bias changes observed between FL communication rounds. We also consider how model parameter updates observed across communication rounds can be used to improve inference of transmitter presence.
    
    \item \textbf{Empirical Evaluation across distributed RFF environments:} We evaluate the efficacy of our framework on multiple real-world RFF datasets across different transmitter distributions, RF environments, and FL communications rounds. 
\end{enumerate}

We begin by discussing related work in Sec. \ref{related_wrks}. We then discuss our methodology in Sec. \ref{sec:methods} (broken down by signal model in Sec. \ref{sec:sig_model}, our considered FL network in Sec. \ref{sec:flm}, and our Bias Margin framework in Sec. \ref{sec:label_leakage}) and present numerical results in Sec. \ref{sec:pereval}, where we benchmark our approach, evaluate our framework in multiple real-world environments, and analyze the impact of additional FL communication rounds on information leakage. Finally, we end with concluding remarks in Sec. \ref{sec:conclusion}.


\section{Related Work} \label{related_wrks}
Deep learning has been widely studied for RF fingerprinting because it allows neural networks to learn transmitter-specific characteristics directly from received signals without requiring manually selected features for identification \cite{oracle, dl_rff, deepradioid, mrfe, riyaz2018radio}. Previous studies have shown that convolutional neural networks (CNNs) can identify individual transmitters using their I/Q samples, including devices manufactured using similar hardware \cite{oracle, riyaz2018radio}. Other studies have investigated how different network architectures, signal preprocessing methods, and wireless channel conditions affect identification performance \cite{dl_rff, deepradioid, mrfe, shen2021lora, alshawabka2020exposing}. These works demonstrate that deep learning can be used for RF fingerprinting across different types of wireless devices and environments. However, most of these studies focus on improving transmitter classification accuracy and making identification more reliable under different signal conditions. In many centralized approaches, training also requires RF recordings collected from different receivers to be available at a central server. Transferring these recordings can introduce communication issues and concerns about exposing the original data. 

FL allows multiple receivers to collaboratively train an RFF classifier without transferring their original RF recordings to a central server. Federated Averaging (FedAvg) \cite{fedavg} is one of the most common approaches, where clients train locally and send their updated model parameters to a server for aggregation. Several studies have applied FL to RF fingerprinting to improve classification performance when the training data has been spread among different receivers \cite{flame, RFF_FL, federated_mta, shen_federated, shi2022fedrfid, wu2021federatedrff}. Some of these approaches use different representations of the receiver RF signals to improve training, while others focus on reducing the effects of non-ideal conditions \cite{flame, RFF_FL, shen_federated, rff_feature_alignment}. These studies show that federated learning can support RF fingerprinting when the receivers do not all collect the same type of data. However, their main focus is, again, improving transmitter identification and training performance rather than investigating the security and privacy leakage concerns associated with FL-based RFF.

In regards to privacy, both centralized and FL-based RFF classifiers are vulnerable to adversarial attacks.
For example, on centralized deep learning-based RFF, adversarial attacks have been shown to induce transmitter misclassification, leading to unauthorized transmitter access \cite{attacks_DL_RFF}. At the same time, in centralized settings, adversarial attacks have also been used to mislead passive eavesdroppers \cite{covertness} during transmitter-receiver communications. In the context of FL networks (not necessarily specific to RFF), previous studies have investigated poisoning attacks, where malicious clients corrupt local training data and model updates to affect global model predictions or insert specific triggers \cite{bhagoji_poisoning, bagdasaryan_backdoor, tolpegin2020data, fang2020local, xie2020dba}. Other studies have shown that carefully designed model poisoning attacks can remain effective against robust aggregation methods \cite{shejwalkar2021manipulating}, while backdoor attacks can be designed to remain effective after normal training continues \cite{zhang2022neurotoxin}. In response, different defense methods have been proposed to reduce the effects of these attacks. For example, robust aggregation methods, such as Krum \cite{krum}, Coordinate median \cite{yin_median}, and Robust Federated Aggregation \cite{robust_aggregation} attempt to reduce the influence of malicious client updates. Other methods, such as FLTrust \cite{fltrust}, use a small trusted dataset at the server to determine how much influence each client update should have on the global model. These methods are useful for protecting the global classifier against malicious updates, but they primarily focus on processing the potentially corrupted model updates that the server receives. They do not investigate the potential of data leakage to a passive eavesdropper merely observing model updates during FL-based RFF. 


Orthogonal to adversarial attacks on local training data in FL networks, prior work has investigated recovering private training data information from gradients and model parameters in general (i.e., not specific to FL-based RFF) FL networks \cite{nasr2019privacy,leakage_collabrative_learning}. For example, Deep Leakage from Gradients (DLG) \cite{deepleakagegradients} can reconstruct training inputs by adjusting estimated samples until their gradients resemble those observed by an attacker. Although this method can recover detailed information about private inputs, the recovered data is not always identical to the original inputs. Thus, DLG may be limited in RFF, since the subtle hardware signature needed for RFF may not be reconstructed perfectly. In addition, some studies have inferred label distributions and recovered labels directly from local model updates \cite{gu2023ldia, chen2024rlu}. Other studies have focused on recovering training labels at specific clients in an FL network rather than reconstructing the original inputs \cite{idlg,llg}. This has been particularly effective in methods such as label leakage attacks using output layer bias gradients, called LLBG, and Empirical Bias Impact (EBI) \cite{harmful_bias}. These studies show that information about private training labels can be recovered from model updates without necessarily reconstructing the original training samples in general FL networks. 

Although the aforementioned studies have investigated label leakage in federated learning, its effects on transmitter-presence privacy in FL-based RFF have received less attention. In this work, we address this gap by developing a framework in which a passive eavesdropper uses an adaptive threshold on output-layer bias changes observed between FL rounds to identify which transmitter classes are present at individual receivers. Our framework uses the observed model updates between FL rounds rather than the gradients at each local receiver. In this capacity, we examine how the behavior of the output-layer bias changes with transmitter overlap, class imbalance, and the number of communication rounds. 

\begin{figure}[t]
    \centering
    \includegraphics[
        width=\columnwidth,
    ]{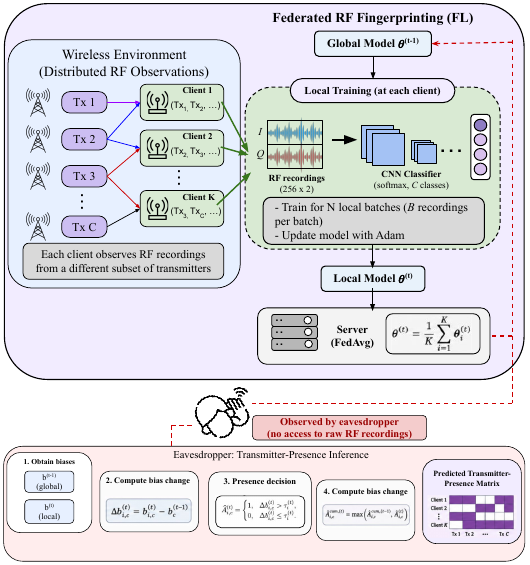}
    \caption{System overview of our proposed Bias Margin framework. Multiple receivers collect private I/Q recordings from different subsets of transmitters and collaboratively train an FL-based RFF classifier. A passive eavesdropper observes the updated model parameters, calculates output-layer bias changes, and estimates which transmitter classes are present at each receiver.}
    \label{fig:system_overview}
\end{figure}
\section{Methodology} \label{sec:methods}

In this section, we describe our proposed framework for transmitter-presence leakage in federated RF fingerprinting, which we call Bias Margin. First, Sec. \ref{sec:sig_model} explains how RF signals are received and represented using their in-phase and quadrature (I/Q) components. Next, Sec. \ref{sec:flm} describes how multiple receivers train a shared RF fingerprinting classifier without sending their original recordings to a central server. Finally, Sec. \ref{sec:label_leakage} develops Bias Margin, where an eavesdropper uses an adaptive threshold based on the classifier's output-layer bias change between FL rounds to estimate which transmitters are present in each receiver's private training dataset. Our overall framework is illustrated in Fig.~\ref{fig:system_overview}.

\subsection{Signal Model} \label{sec:sig_model}
We consider a wireless network containing a set of transmitters $\mathcal{C}=\{1,\ldots,C\}$, where $|\mathcal{C}|$ is the total number of transmitters, and $K$ receivers. We assume that each transmitter is only serviced by one receiver per transmission (although, on a different transmission, a different receiver may service the signal). Under this design, the FL objective is to perform RFF by training a distributed model in which the local data at each receiver is not centralized for training. 

We let $s_c[n]$ represent the original discrete-time signal generated by transmitter $c$, where $n$ represents the time-sample index. Before the signal is transmitted, the hardware of the transmitter introduces small changes to the waveform. These effects can be represented using a function $f_c(\cdot)$, so the transmitted signal becomes
\begin{equation}
    u_c[n]=f_c(s_c)[n],
    \label{eq:transmitted_signal}
\end{equation}
where $u_c[n]$ is the signal after the effects of the transmitter's hardware have been introduced. The function $f_c(\cdot)$ can be different for each transmitter because of the differences in their hardware. 
After transmission, the signal travels through a wireless channel before reaching receiver $i$. The received signal can be written as
\begin{equation}
    r_{i,c}[n]=(h_{i,c}*u_c)[n]+w_i[n],
    \label{eq:received_signal}
\end{equation}
where $h_{i,c}$ represents the wireless channel between transmitter $c$ and receiver $i$, $*$ denotes convolution, and $w_i[n]$ represents additive noise at the receiver. The channel, $h_{i,c}$, also accounts for the effects of the wireless channel, including fading and multi-path propagation. In this framework, each recording is assumed to contain a signal from one transmitter rather than a superposition of signals from multiple transmitters. 


We consider an observation window at each receiver consisting of $L$ time samples. The received signal is thus represented by $\mathbf{r}_{i,m}\in\mathbb{C}^{L}$, where $m$ indexes the received signal at receiver $i$. For compatibility with real-valued FL classifiers, this signal is mapped to a real-valued matrix $\mathbf{x}_{i,m}\in\mathbb{R}^{L\times 2}$, where the first and second columns contain real and imaginary components of the received signal, respectively. Each signal is normalized to unit average signal power before being used by the classifier. 

Each receiver collects its own dataset containing the received I/Q recordings and their corresponding transmitter labels. The local dataset at receiver $i$ is represented as 
\begin{equation}
    \mathcal{D}_i=
    \left\{(\mathbf{x}_{i,m},y_{i,m})\right\}_{m=1}^{M_i},
    \label{eq:local_dataset}
\end{equation}
where $M_i$ represents the number of signals collected by receiver $i$, $\mathbf{x}_{i,m}$ is the normalized I/Q recording, and $y_{i,m}\in\mathcal{C}$ represents the transmitter that produced recording $m$. 

The set of transmitters represented in receiver $i$'s private dataset can be written as 
\begin{equation}
    \mathcal{S}_i=
    \left\{c\in\mathcal{C}:\exists m\in\{1, \cdots, M_{i}\}: y_{i,m}=c\right\}.
    \label{eq:transmitter_set}
\end{equation}
The set $\mathcal{S}_i$ contains every transmitter class that has at least one recording in receiver $i$'s dataset. Different receivers do not necessarily have the same transmitter classes. One receiver may only collect signals from a few nearby transmitters, while another receiver may collect signals from a different subset of transmitters. The same transmitter can also appear in the datasets of multiple receivers. In our framework, the goal of the eavesdropper is to estimate these sets by passively observing the communications between each receiver and the central server facilitating FL without access to the original recordings or their labels. 

The actual transmitter-presence information is represented by a binary matrix $\mathbf{A}\in\{0,1\}^{K\times C}$, where each row represents a receiver and each column represents a transmitter class. Its individual entries are defined as 
\begin{equation}
    A_{i,c}=\begin{cases}
    1, & c\in\mathcal{S}_i,\\
    0, & c\notin\mathcal{S}_i,
    \end{cases}
    \label{eq:true_presence}
\end{equation}
where $A_{i,c}=1$ means that receiver $i$ contains at least one recording from transmitter $c$, while $A_{i,c}=0$ means that the transmitter is absent from the receiver's dataset. The actual labels are only used to evaluate the attack and are not provided to the eavesdropper. 

\subsection{Federated Learning Model} \label{sec:flm}
The RF fingerprinting classifier is trained using federated learning, where the receivers act as individual clients and a central server maintains the shared global model. Instead of sending their original RF recordings to the server, each receiver trains a local copy of the classifier using its own dataset. After local training, the updated model parameters are returned to the server and combined to produce a new global model. 

Let $\boldsymbol{\theta}$ represent the trainable parameters of the RF fingerprinting classifier, including its weights and biases. The classifier is represented by a function $f_{\boldsymbol{\theta}}:\mathbb{R}^{L\times2}\rightarrow\mathbb{R}^{C}$, which takes an I/Q recording as input and outputs a probability for each of the $C$ transmitter classes. 
The classifier contains a final output layer with one neuron corresponding to each transmitter class. Let $\mathbf{a}$ represent the feature vector obtained from the penultimate hidden layer. The output of the final classification layer is calculated using a weight matrix and bias vector, represented as 
\begin{equation}
    \begin{aligned}
    \mathbf{z}(\mathbf{a})
    &=\mathbf{W}^{T}\mathbf{a}+\mathbf{b},\\
    \mathbf{b}&=[b_1,b_2,\ldots,b_C]^T,
    \end{aligned}
    \label{eq:output_layer}
\end{equation}
where $\mathbf{W}$ contains the output-layer weights and $\mathbf{b}$ contains the bias parameters associated with all $C$ transmitter classes. Each transmitter has its own output neuron and corresponding bias $b_c$, which will be the parameters analyzed by the passive eavesdropper (further discussed in Sec. \ref{sec:label_leakage}). The final layer applies softmax to calculate the probability of the recording belonging to each transmitter. The transmitter with the highest probability is selected as the predicted class.

During training, the transmitter labels are converted into one-hot vectors containing $C$ values, and categorical cross-entropy is used to measure the difference between the predicted probabilities and the correct transmitter label. For one recording, the loss is calculated as 
\begin{equation}
    \mathcal{L}(\boldsymbol{\theta};\mathbf{x}_{i,m},\mathbf{y}_{i, m})
    =-\sum_{c=1}^{C}y_c\log p_c(\mathbf{x}_{i,m}),
    \label{eq:cross_entropy}
\end{equation}
where $y_c$ is the one-hot label value for transmitter $c$ and $p_c(\mathbf{x})$ is the probability assigned to that transmitter by the classifier. 

Each receiver trains its local classifier to reduce the average loss over its private dataset. Since all receivers are contributing to the same global model, the overall objective is to minimize the average loss across the receivers. The local and global objectives are represented as 
\begin{equation}
    F_i(\boldsymbol{\theta}) =\frac{1}{M_i}\sum_{m=1}^{M_i} \mathcal{L}(\boldsymbol{\theta}; \mathbf{x}_{i,m},\mathbf{y}_{i,m})
\end{equation}
and
\begin{equation}
    F(\boldsymbol{\theta})
    =\sum_{i=1}^{K} \frac{|\mathcal{D}_i|}{\sum_{j=1}^{K}|\mathcal{D}_j|} F_i(\boldsymbol{\theta}),
    \label{eq:federated_objective}
\end{equation}
respectively, where $F_i(\boldsymbol{\theta})$ represents the average loss at receiver $i$, while $F(\boldsymbol{\theta})$ represents the overall federated learning objective. Federated training takes place over $T$ communication rounds, indexed by $t=1,\ldots,T$. Let $\boldsymbol{\theta}^{(0)}$ represent the initial global model. At the beginning of every round $t$, the server sends the current global parameters $\boldsymbol{\theta}^{(t-1)}$ to all receivers. Each receiver starts with the same global model and trains locally on its own RF dataset, $\mathcal{D}_i$. All receivers perform the same number of local training steps, denoted by $N$. Each step uses a mini-batch containing $B$ recordings randomly selected with replacement. The Adam optimizer \cite{kingma2015adam} is used to update the model parameters after each mini-batch. 

After completing local training, receiver $i$ returns its updated parameters $\boldsymbol{\theta}_i^{(t)}$ to the server. The server aggregates the model parameters from each receiver according to 
\begin{equation}
    \boldsymbol{\theta}^{(t)}
    =\sum_{i=1}^{K} \frac{|\mathcal{D}_i|}{\sum_{j=1}^{K}|\mathcal{D}_j|}
    \boldsymbol{\theta}_i^{(t)}.
    \label{eq:fedavg}
\end{equation}
The server averages the corresponding weights and biases from all $K$ receivers to produce the global model for the next communication round. This process continues until all $T$ communication rounds are complete. Note that in our framework, every local classifier contains an output neuron for all $C$ transmitter classes, even when a receiver only has recordings from a subset of them. Since softmax uses the outputs from all the neurons when calculating probabilities, training on one transmitter also affects the gradients associated with other transmitter classes. As a result, the output-layer biases for all transmitter classes can change during local training. Our proposed eavesdropper uses these changes to estimate which transmitters are present at each receiver. 



\subsection{Bias Margin} \label{sec:label_leakage}


\textbf{Eavesdropper's Objective:} We now consider the presence of a passive eavesdropper observing the FL-based RFF training described in Sec. \ref{sec:sig_model} and Sec. \ref{sec:flm}. The goal of the eavesdropper is to determine which transmitters are present in each receiver's private dataset using only the model parameters collected during FL. More specifically, the eavesdropper attempts to recover the transmitter set $\mathcal{S}_i$ for each receiver without reconstructing the original RF signals. By obtaining this information in this fashion, the adversary can gain access to specific transmitter-receiver communications for a variety of malicious tasks such as transmitter impersonation or jamming. The eavesdropper achieves this objective through our proposed Bias Margin framework developed in this section.

\textbf{Threat Model:} Here, we consider an eavesdropper that can obtain the global model parameters at the beginning of each communication round, sent from the server to the local receivers, and the individual local model parameters returned by the receivers after training. The eavesdropper does not have access to the original RF recordings or their labels and does not change the training process by perturbing the model parameters or local datasets. We also assume that the adversary can observe the individual model updates before they are combined by the central server. Moreover, in our considered threat model, the eavesdropper does not have access to the intermediate gradient updates at each receiver, further limiting its knowledge level. 

Since the eavesdropper can observe the model parameters between FL communication rounds, they know the structure of the global classifier, including the number of output neurons and their corresponding class indices. In FL, every receiver uses the same classifier and label encoding, so each output neuron represents the same transmitter class across all clients. The eavesdropper can therefore examine the bias changes associated with each class to determine which transmitter classes are present at individual receivers. However, identifying the actual physical transmitters requires knowing the mapping between the class indices and transmitter identities. As a result, without this information, the eavesdropper can only determine which transmitter classes are present in the receivers, but not the identities of the devices themselves.

\textbf{Output-layer Bias Gradients:} To achieve the eavesdropper's objective, we propose using an adaptive threshold based on the changes in the classifier's output-layer bias parameters to infer transmitter presence. Since each transmitter class is represented by a separate output neuron, the changes in these biases can provide information about which classes were used during local training. To understand how the output-layer biases leak label information, we first examine the calculation of the gradients during training. Recall that the classifier's final layer contains a separate bias parameter $b_c$ for each transmitter class, as shown in (\ref{eq:output_layer}). The classifier uses softmax to calculate the transmitter probabilities and categorical cross-entropy to measure the training loss. Taking the gradient of the loss with respect to the output-layer bias gives
\begin{equation}
    \frac{\partial\mathcal{L}}{\partial b_c}
    =p_c(\mathbf{a})-y_c
    \label{eq:output_bias_gradient}
\end{equation}
where $p_c(\mathbf{a})$ represents the predicted probability for transmitter $c$ given the feature vector $\mathbf{a}$, and $y_c$ is the corresponding one-hot label value. This relationship shows that the bias gradient depends on both the probability assigned to a transmitter and whether that transmitter is the correct label for the recording. 

For a mini-batch containing $B$ signals, with each mini-batch being indexed from $s = 1, 2, \cdots, N$, the updated model parameters are calculated by performing one learning iteration (e.g., using stochastic gradient descent (SGD) or Adam \cite{kingma2015adam}) per batch. Let $\overline{p}_{i,c}^{(t,s)}$ represent the average probability assigned to transmitter $c$ during local training step $s$ of communication round $t$, and let $q_{i,c}^{(t,s)}$ represent the fraction of signals in that mini-batch that actually belong to transmitter $c$. The resulting gradient is 
\begin{equation}
    g_{i,c}^{(t,s)}
    =\overline{p}_{i,c}^{(t,s)}
    -q_{i,c}^{(t,s)},
    \label{eq:class_bias_gradient}
\end{equation}
where the subscripts $i$ and $c$ represent the receiver and transmitter class, respectively. The superscripts $t$ and $s$ represent the communication round and local training step. The gradient $g_{i,c}^{(t,s)}$ is a scalar because it corresponds to the bias of one output neuron. The first term represents the average probability assigned to transmitter $c$ across the mini-batch, while the second term represents how frequently that transmitter appears in the actual training labels. 

If transmitter $c$ is absent from a mini-batch, none of the recordings have its label. This means that $q_{i,c}^{(t,s)}=0$, so the bias gradient becomes positive because the predicted probabilities from softmax are positive. Under standard gradient descent, subtracting a positive gradient causes the corresponding bias to decrease. The same direction of change occurs with SGD or Adam when the gradients remain positive and the optimizer's running averages start at zero. If transmitter $c$ is included in the mini-batch, its class fraction becomes greater than zero. When $q_{i,c}^{(t,s)}>\overline{p}_{i,c}^{(t,s)}$, the gradient becomes negative, which contributes towards increasing the corresponding bias. 

However, the presence of a transmitter does not guarantee that its bias will increase during every training step. The direction of the gradient also depends on the probabilities predicted by the classifier. If a transmitter is completely absent from a receiver's dataset, its bias is expected to decrease during local training under the considered training setup. A transmitter that is present may produce either a positive or negative bias change depending on the training data and the classifier's predictions. As a result, the separation between strongly negative and less-negative bias changes can provide information about which transmitter classes were used during local training. 

\textbf{Calculating Bias Changes Across Communication Rounds:} At the beginning of each communication round $t$, every receiver starts with the same global parameters $\boldsymbol{\theta}^{(t-1)}$. The final classification layer contains the global bias vector $\mathbf{b}^{(t-1)}$, where each element corresponds to one transmitter class. After receiver $i$ completes its local training steps, its output-layer bias vector becomes $\mathbf{b}_i^{(t)}$. The eavesdropper obtains the final local model parameters and compares the output-layer biases against those of the global model from the beginning of the same communication round. The change in bias is calculated as 
\begin{equation}
    \begin{aligned}
    \Delta\mathbf{b}_i^{(t)}
    &=\mathbf{b}_i^{(t)}
    -\mathbf{b}^{(t-1)},\\
    \Delta b_{i,c}^{(t)}
    &=b_{i,c}^{(t)}
    -b_c^{(t-1)},
    \end{aligned}
    \label{eq:bias_difference}
\end{equation}
where $\Delta\mathbf{b}_i^{(t)}$ is the vector containing the bias changes for all transmitter classes at receiver $i$, while $\Delta b_{i,c}^{(t)}$ represents the individual bias change for transmitter $c$. The terms $b_{i,c}^{(t)}$ and $b_c^{(t-1)}$ represent the final local bias and starting global bias, respectively. 

A positive bias difference means that the final local bias is greater than the starting global bias, while a negative difference means that the bias decreased during local training. The calculation is performed for all $C$ transmitter classes at every receiver during each communication round. The starting global model is used for this comparison because the goal is to determine how the parameters changed while the receiver trained on its own dataset. Comparing the final local model against the global model from the beginning of the same round allows the eavesdropper to examine the changes produced by that receiver's local training. 

The final bias difference is produced by the updates made during $N$ mini-batches. Although SGD and Adam optimizers update the parameters after every mini-batch, the eavesdropper does not need to obtain the gradients from individual training steps. The attack only requires the output-layer bias parameters from the starting global model and final local model.

\textbf{Transmitter-Presence Prediction:} After calculating the bias differences, the eavesdropper uses an adaptive threshold to estimate which transmitters are present in the receiver's local dataset. The eavesdropper relies on the notion that absent transmitters tend to have strongly negative bias changes, while a present transmitter may have a smaller negative change even if its bias does not increase. The threshold is calculated separately for each receiver and communication round using only the bias changes observed during that round. 

First, the $C$ bias differences are sorted from the smallest to largest. Let $d_{i,(1)}^{(t)} \leq \cdots \leq d_{i,(C)}^{(t)}$ represent these sorted values. We then look at the gaps between neighboring values that are both negative. The candidate gaps and the total range are defined as 
\begin{equation}
\begin{aligned}
G_{i,j}^{(t)}
  &= d_{i,(j+1)}^{(t)}-d_{i,(j)}^{(t)},\\
R_i^{(t)}
  &= d_{i,(C)}^{(t)}-d_{i,(1)}^{(t)}.
\end{aligned}
\label{eq:margin_gap}
\end{equation}%
If there is at least one candidate gap, the eavesdropper selects the largest one, indexed by $j^*$. To avoid moving the threshold when the separation is too small, the selected gap must be at least a fraction $\beta$ (empirically determined) $0 < \beta < 1$ of the full range of bias changes. The threshold is calculated as 
\begin{equation}
m_i^{(t)}
=\frac{
d_{i,(j^*)}^{(t)}
+d_{i,(j^*+1)}^{(t)}
}{2}.
\label{eq:margin_midpoint}
\end{equation}
Before using this midpoint, the eavesdropper checks whether the selected gap is at least the fraction $\beta$ of the full range of bias changes. The final threshold is calculated as
\begin{equation}
\tau_i^{(t)}=
\begin{cases}
m_i^{(t)},
& G_{i,j^*}^{(t)}\geq \beta R_i^{(t)},\\
0,
& \text{otherwise}.
\end{cases}
\label{eq:margin_threshold}
\end{equation}
The midpoint is used only when there is at least one eligible gap, the total range is greater than zero, and the selected gap passes $\beta$. Otherwise, the threshold remains zero. When the midpoint is used, the threshold becomes negative, allowing some present transmitters with slightly decreasing biases to be detected. 

After calculating the threshold, the eavesdropper predicts transmitter presence using
\begin{equation}
\widehat{A}_{i,c}^{(t)}=
\begin{cases}
1, & \Delta b_{i,c}^{(t)}>\tau_i^{(t)},\\
0, & \Delta b_{i,c}^{(t)}\leq\tau_i^{(t)},
\end{cases}
\label{eq:presence_prediction}
\end{equation}
where $\widehat{A}_{i,c}^{(t)}=1$ means that transmitter $c$ is predicted to be present at receiver $i$ during round $t$. A value of 0 means that the transmitter was not detected during that round. The predictions form the matrix $\widehat{\mathbf{A}}^{(t)}\in\{0,1\}^{K\times C}$. Since the threshold is calculated using only the current round's bias changes, the eavesdropper can make a prediction after observing a single model exchange without waiting for the remaining rounds. However, using a negative threshold can also introduce false positives if an absent transmitter falls above the selected threshold. 

\textbf{Accumulating Detections Across Communication Rounds:} A transmitter that is present at a receiver may not be detected during every communication round. To account for this, the eavesdropper also keeps track of all the positive detections collected throughout the FL training process.  Let $\widehat{\mathbf{A}}^{\mathrm{cum},(t)}$ represent the cumulative transmitter-presence matrix after observing rounds $1$ through $t$. The matrix is initialized as $\widehat{\mathbf{A}}^{\mathrm{cum},(0)} =\mathbf{0}_{K\times C}$, since no transmitters have been detected before training begins. The cumulative prediction is calculated as 
\begin{equation}
    \begin{aligned}
    \widehat{A}_{i,c}^{\mathrm{cum},(t)}
    &=\max_{1\leq t' \leq t}
    \widehat{A}_{i,c}^{(t')}\\
    &=\max\left(
    \widehat{A}_{i,c}^{\mathrm{cum},(t-1)},
    \widehat{A}_{i,c}^{(t)}
    \right),
    \end{aligned}
    \label{eq:cumulative_presence}
\end{equation}
where $t'$ represents the communication rounds observed up to round $t$. The maximum operation is used to keep the cumulative prediction at 1 if a transmitter was detected during any previous round. If the transmitter has not been detected in any of the observed rounds, its cumulative prediction remains 0. This allows the eavesdropper to keep information recovered from earlier model updates, even when a transmitter does not produce a positive bias change during a later round. As more communication rounds are observed, the eavesdropper has more opportunities to detect transmitters that were missed in earlier rounds. However, the cumulative method also keeps any incorrect positive detections, which can improve recall, but it does not necessarily improve precision or the overall F1-score. 

\textbf{Overall Bias Margin Protocol:} At the beginning of each round, the server distributes the current global model to all receivers. Each receiver initializes a local copy of the model and trains using its own RF recordings. After completing $N$ batches, the receiver returns its final local parameters to the server. The eavesdropper observes the global model and the local models before aggregation. It calculates the bias changes for each transmitter class and uses the adaptive threshold to produce the single-round transmitter-presence matrix $\widehat{\mathbf{A}}^{(t)}$. These predictions are then combined with the detections from previous rounds to update the cumulative matrix $\widehat{\mathbf{A}}^{\mathrm{cum},(t)}$. The server performs FedAvg using the locally trained models to produce the global model for the next round. The process repeats for all $T$ communication rounds. The eavesdropper only observes the parameters exchanged during normal federated training. It does not observe or interfere with the local training, modify the returned model parameters, or interfere with the server's aggregation process. The local datasets shown in the algorithm belong to the receivers and are not available to the eavesdropper. Our complete Bias Margin approach is summarized in Algorithm~\ref{alg:rff_label_leakage}. 
\begin{algorithm}[t]
\caption{Bias Margin}
\label{alg:rff_label_leakage}
\begin{algorithmic}[1]

\Require $K$ receivers, local datasets
$\{\mathcal{D}_i\}_{i=1}^{K}$,
$C$ transmitter classes,
initial global parameters $\boldsymbol{\theta}^{(0)}$,
$T$ rounds, $N$ local batches, batch size $B$

\Ensure Final global model $\boldsymbol{\theta}^{(T)}$
and cumulative presence matrix
$\widehat{\mathbf{A}}^{\mathrm{cum},(T)}$

\State $\widehat{\mathbf{A}}^{\mathrm{cum},(0)}
\gets \mathbf{0}_{K\times C}$

\For{$t=1,\ldots,T$}

    \State Broadcast $\boldsymbol{\theta}^{(t-1)}$
    to all receivers

    \State Observe global biases $\mathbf{b}^{(t-1)}$

    \For{$i=1,\ldots,K$}

        \State $\boldsymbol{\theta}_i^{(t)}
        \gets \boldsymbol{\theta}^{(t-1)}$

        \State Initialize a new Adam optimizer

        \For{$s=1,\ldots,N$}
            \State Sample $B$ recordings from
            $\mathcal{D}_i$ with replacement

            \State Update $\boldsymbol{\theta}_i^{(t)}$
            using Adam
        \EndFor

        \State Observe final local biases
        $\mathbf{b}_i^{(t)}$

        \State $\Delta\mathbf{b}_i^{(t)}
        \gets \mathbf{b}_i^{(t)}
        -\mathbf{b}^{(t-1)}$

        \State Sort $\Delta\mathbf{b}_i^{(t)}$
        into $d_{i,(1)}^{(t)},\ldots,d_{i,(C)}^{(t)}$

        \State $\tau_i^{(t)}\gets 0$

        \State Calculate $R_i^{(t)}$ using
        (\ref{eq:margin_gap})

        \State Find gaps between adjacent
        negative sorted values

        \If{an eligible gap exists and $R_i^{(t)}>0$}

            \State Find largest eligible
            gap $G_{i,j^*}^{(t)}$

            \If{$G_{i,j^*}^{(t)}
            \geq \beta R_i^{(t)}$}

                \State $\tau_i^{(t)}
                \gets m_i^{(t)}$

            \EndIf
        \EndIf

        \For{$c=1,\ldots,C$}

            \State $\widehat{A}_{i,c}^{(t)}
            \gets \mathbb{1}[
            \Delta b_{i,c}^{(t)}>\tau_i^{(t)}]$

            \State $\widehat{A}_{i,c}^{\mathrm{cum},(t)}
            \gets \max\bigl(
            \widehat{A}_{i,c}^{\mathrm{cum},(t-1)},
            \widehat{A}_{i,c}^{(t)}
            \bigr)$

        \EndFor

    \EndFor

    \State $\boldsymbol{\theta}^{(t)}
    =\sum_{i=1}^{K} \frac{|\mathcal{D}_i|}{\sum_{j=1}^{K}|\mathcal{D}_j|}
    \boldsymbol{\theta}_i^{(t)}$

\EndFor

\State \textbf{return}
$\boldsymbol{\theta}^{(T)},
\widehat{\mathbf{A}}^{\mathrm{cum},(T)}$

\end{algorithmic}
\end{algorithm}


\section{Performance Evaluation} \label{sec:pereval}
In this section, we evaluate how well the proposed eavesdropper can recover transmitter-presence information from the model updates exchanged during FL-based RFF on real-world data. Sec. \ref{sec:ES} describes the empirical setup, including the datasets, classifier architecture, FL training parameters, and transmitter distributions considered in our experiments. Sec. \ref{sec:results} presents numerical results and benchmarks Bias Margin against other state-of-the-art label leakage frameworks. 

\subsection{Empirical Setup} \label{sec:ES}
We evaluate our framework on the ORBIT RFF dataset \cite{orbit} and the POWDER dataset \cite{powder}. The ORBIT dataset contains Wi-Fi preamble recordings collected from different wireless transmitters across multiple measurement days on the ORBIT testbed. We use 50 transmitter classes, with 35,028 training samples, 3,878 validation samples, and 26,330 testing samples. The POWDER dataset contains RF recordings from four transmitters, from four specific buildings, identified as BES, Browning, Honors, and MEB. The recordings used in our experiments are separated into two measurement days. Day 1 recordings are used for training and validation, while Day 2 is reserved for testing. Using a different measurement day for testing allows the classifier to be evaluated using recordings collected under different conditions from those used in training, which is known to negatively impact RFF \cite{alshawabka2020exposing,powder}. We select up to 1,000 signals per transmitter from each day, with 10\% of the Day 1 recordings reserved for validation. For POWDER, we use 3,600 training samples, 400 validation samples, and 4,000 testing samples across the four transmitter classes. 

For both datasets, the RF signals are divided into windows containing 256 time samples. Each receiver contains its own local dataset, representing different transmitter classes at each client. We note that all local datasets are disjoint so that no samples overlap. 

\begin{table}[t]
    \centering
    \caption{CNN Classifier Architecture}
    \label{tab:cnn_architecture}
    \renewcommand{\arraystretch}{1.1}
    \setlength{\tabcolsep}{4pt}
    \small
    \begin{tabular}{lccc}
        \hline
        \textbf{Layer} & \textbf{Kernel} &
        \textbf{Activation} & \textbf{Output Shape} \\
        \hline
        Input & -- & -- & $256\times2\times1$ \\
        Conv2D + BN & $7\times2$ & ReLU & $256\times2\times16$ \\
        Max Pooling & $2\times1$ & -- & $128\times2\times16$ \\
        Conv2D + BN & $5\times1$ & ReLU & $128\times2\times32$ \\
        Max Pooling & $2\times1$ & -- & $64\times2\times32$ \\
        Conv2D + BN & $3\times1$ & ReLU & $64\times2\times64$ \\
        Max Pooling & $2\times1$ & -- & $32\times2\times64$ \\
        Conv2D + BN & $3\times1$ & ReLU & $32\times2\times128$ \\
        Global Avg. Pooling & -- & -- & $128$ \\
        Dense & -- & ReLU & $128$ \\
        Dropout (0.3) & -- & -- & $128$ \\
        Output (Dense) & -- & Softmax & $C$ \\
        \hline
    \end{tabular}
    \vspace{3pt}

    {\footnotesize
    \textit{Note:} BN denotes batch normalization.
    All convolutional layers use same padding and
    unit stride. Max-pooling layers use a stride
    of $(2,1)$. $C$ denotes the number of
    transmitter classes.\par}
\end{table}

\begin{table*}[t]
    \centering
    \caption{Experimental Configurations for Federated RF Fingerprinting}
    \label{tab:experimental_setup}

    \renewcommand{\arraystretch}{1.15}
    \setlength{\tabcolsep}{5pt}
    \small

    \begin{tabular}{llcccccc}
        \hline
        Dataset & Distribution & Tx & Clients &
        Repeats & Rounds & $\alpha$ & Train Samples \\
        \hline

        ORBIT & No overlap
        & 50 & 10 & 1 & 100 & -- & 35,028 \\

        ORBIT & Balanced overlap
        & 50 & 10 & 5 & 100 & -- & 35,028 \\

        ORBIT & Imbalanced overlap
        & 50 & 10 & 5 & 100 & 1.0 & 35,028 \\

        \hline

        POWDER & No overlap
        & 4 & 4 & 1 & 80 & -- & 3,600 \\

        POWDER & Balanced overlap
        & 4 & 4 & 3 & 80 & -- & 3,600 \\

        POWDER & Imbalanced overlap
        & 4 & 4 & 3 & 80 & 1.0 & 3,600 \\

        \hline
    \end{tabular}

    \par\vspace{4pt}

    \begin{minipage}{0.95\textwidth}
        \footnotesize
        \raggedright
        \textit{Note:} Tx and Clients denote the number of
        transmitters and receivers, Repeats denotes the number
        of receivers assigned to each transmitter, Rounds denotes
        the number of FL communication rounds, $\alpha$ is the
        Dirichlet concentration parameter, and Train Samples
        denotes the total number of training recordings.
        These configurations were chosen to allow us to examine the individual
        effects of transmitter overlap and class imbalance on
        information leakage across different RF environments.
    \end{minipage}
\end{table*}

The RF fingerprinting classifier is a convolutional neural network (CNN) with the architecture shown in Table~\ref{tab:cnn_architecture}. The same architecture is used across all experiments, with the number of output neurons corresponding to the number of transmitter classes, $C$. The classifier is trained using categorical cross-entropy and the Adam optimizer with a learning rate of 0.0001.

For FL between the receivers and server, we apply FedAvg \cite{fedavg} with $B=64$, 10 local training batches per communication round, and $\beta = 0.15$. The 50-transmitter ORBIT experiments use 10 receivers and 100 communication rounds. For POWDER, the balanced and class-imbalanced experiments use 4 clients and 80 communication rounds. All clients participate in each communication round and their updated model parameters use weighted averaging according to (\ref{eq:fedavg}) to produce the next global model.

The FL configurations used in our experiments are summarized in Table~\ref{tab:experimental_setup}. Three different client data distributions are considered. For no overlap, each transmitter is assigned to only one receiver, meaning that each receiver has a separate group of transmitter classes. For balanced overlap, the same transmitter can appear at multiple receivers, and its signals are distributed evenly among those receivers. The number of receivers sharing each transmitter is controlled by the class-repeats parameter. We also introduce  class imbalance using Dirichlet sampling with $\alpha=1.0$, where the transmitter assignments remain the same as in the balanced overlapping case, but the recordings are divided unevenly among the assigned receivers. This allows us to see whether transmitters with fewer local recordings are more difficult for the eavesdropper to detect. 


As benchmarks, we use update-based adaptations of LLG, LLBG, and EBI \cite{llg,harmful_bias}. LLG examines changes in final-layer weights, while LLBG and EBI use information from final-layer biases and additional label-reconstruction procedures. All four methods observe the same starting global model and final local model. The parameter differences are not exact mini-batch gradients since the receivers perform ten local updates before returning their models. The three baselines therefore use gradient-like approximations, and their reconstruction outputs are converted into transmitter-presence predictions. The baseline settings remain fixed across the experiments. 

\subsection{Results} \label{sec:results}

We evaluate Bias Margin by first examining how output-layer bias changes reveal transmitter-presence information. We then investigate how much information the eavesdropper can recover from additional communication rounds, compare the performance of Bias Margin with three update-based baselines, and examine how transmitter overlap and class imbalance affect the amount of information leaked. 

\begin{figure}[t]
    \centering
    \includegraphics[
        width=\columnwidth,
        height=0.27\textheight,
        keepaspectratio
    ]{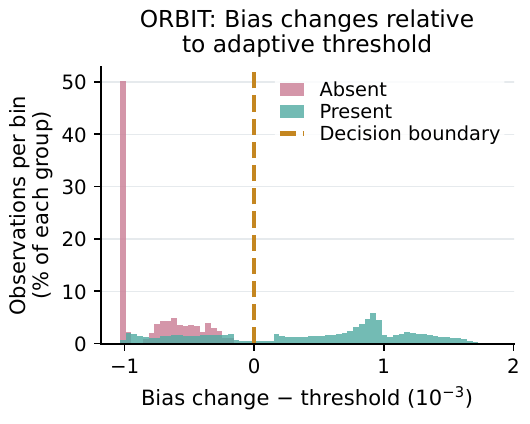}
    \caption{Output-layer bias changes relative to the adaptive threshold in class-imbalanced ORBIT. Observations from all communication rounds are included. Each group is normalized separately as a percentage per histogram bin.}
    \label{fig:bias_distribution}
\end{figure}

\textbf{Transmitter-Presence Leakage from Bias Changes:} We first show that the output-layer bias changes behave differently for present and absent transmitters, allowing the eavesdropper to distinguish between the two groups. Fig.~\ref{fig:bias_distribution} shows the bias-change distributions for present and absent transmitters in the class-imbalanced ORBIT experiment. Each observation represents a transmitter at one receiver during one communication round. The horizontal axis shows the bias change after subtracting the adaptive threshold calculated for that receiver and round, so zero represents the detection boundary. The pink observations correspond to absent transmitters, while the teal observations correspond to present transmitters. From Fig. \ref{fig:bias_distribution}, we see that most absent-transmitter changes are concentrated near $-0.001$ relative to the threshold, while the present-transmitter changes are spread across a wider range. The separation between these groups demonstrates that the adaptive threshold can recover transmitter-presence information without the original RF recordings. However, some present transmitters also fall below the detection boundary, meaning that observing a single communication round may not reveal all transmitters present at a receiver. In addition, although the distributions are distinguishable, the adaptive threshold does not guarantee that an absent transmitter will always remain below the detection boundary. These observations motivate the eavesdropper to collect model updates across multiple communication rounds. 

\begin{figure}[t]
    \centering
    \includegraphics[
        width=\columnwidth,
        height=0.27\textheight,
        keepaspectratio
    ]{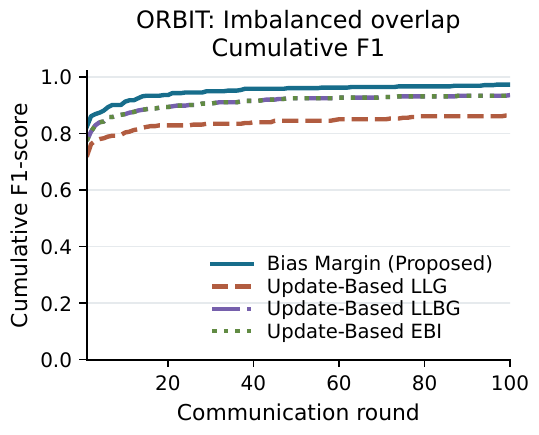}
    \caption{Cumulative transmitter-presence F1-score across 100 communication rounds for class-imbalanced ORBIT. Bias Margin is compared with update-based LLG, LLBG, and EBI.}
    \label{fig:orbit_cumulative_f1}
\end{figure}

\textbf{Impact of First and Additional Communication Rounds:} We now analyze the eavesdropper's ability to determine transmitter presence from the very first FL communication round. Table~\ref{tab:method_comparison} summarizes the first-round and final cumulative F1-scores for the eavesdropper's ability to determine transmitter presence in the overlapping transmitter label settings. We leave out the no-overlap configurations because all four methods achieve an F1-score of 1.000 from the first round in both datasets. In balanced overlapping ORBIT, Bias Margin achieves 0.998 in the first round, compared with 0.829 for LLG and 0.918 for LLBG and EBI. In balanced overlapping POWDER, Bias Margin achieves 1.000 in the first round, while LLG reaches 0.957 and LLBG and EBI reach 0.857. Under class imbalance, Bias Margin also has the highest first-round F1-score in ORBIT, while all four methods start at 0.737 in imbalanced POWDER. These results show that the eavesdropper does not need to wait for the completion of FL to obtain transmitter-presence information.

By observing additional communication rounds, the eavesdropper can recover transmitter-receiver relationships that were not detected in earlier rounds. Fig.~\ref{fig:orbit_cumulative_f1} shows the cumulative F1-score for the class-imbalanced ORBIT experiment across communication rounds. Bias Margin begins with an F1-score of 0.824 in round 1 and reaches 0.973 after 100 rounds. Update-Based LLG reaches 0.864, while LLBG and EBI both reach 0.936. Similarly, although all four methods start with the same F1-score in imbalanced POWDER, their cumulative results separate as training continues. Although all four methods eventually achieve perfect detection under balanced conditions, Bias Margin requires fewer observed communication rounds to achieve complete or near-complete detection. Thus, the advantage of Bias Margin under balanced conditions is primarily how early the information can be recovered, while under class imbalance, it also recovers more information by the end of training.

\begin{table*}[!t]
\centering

\caption{First-Round and Final Cumulative F1-Scores
Under Overlapping Client Distributions}

\label{tab:method_comparison}

\renewcommand{\arraystretch}{1.2}
\setlength{\tabcolsep}{6pt}
\small

\begin{tabular}{llcccc}
\hline
Dataset & Distribution &
Bias Margin (proposed) &
LLG & LLBG & EBI \\
\hline

ORBIT & Balanced overlap &
\textbf{0.998 / 1.000} &
0.829 / 1.000 &
0.918 / 1.000 &
0.918 / 1.000 \\

ORBIT & Imbalanced overlap &
\textbf{0.824 / 0.973} &
0.718 / 0.864 &
0.775 / 0.936 &
0.775 / 0.936 \\

POWDER & Balanced overlap &
\textbf{1.000 / 1.000} &
0.957 / 1.000 &
0.857 / 1.000 &
0.857 / 1.000 \\

POWDER & Imbalanced overlap &
\textbf{0.737 / 0.909} &
0.737 / 0.800 &
0.737 / 0.800 &
0.737 / 0.800 \\

\hline
\end{tabular}

\vspace{3pt}

{\footnotesize
\textit{Note:} Each entry reports first-round /
final cumulative F1. LLG, LLBG, and EBI
are update-based adaptations.\par}

\end{table*}

\begin{figure}[t]
    \centering
    \includegraphics[
        width=\columnwidth,
        height=0.30\textheight,
        keepaspectratio
    ]{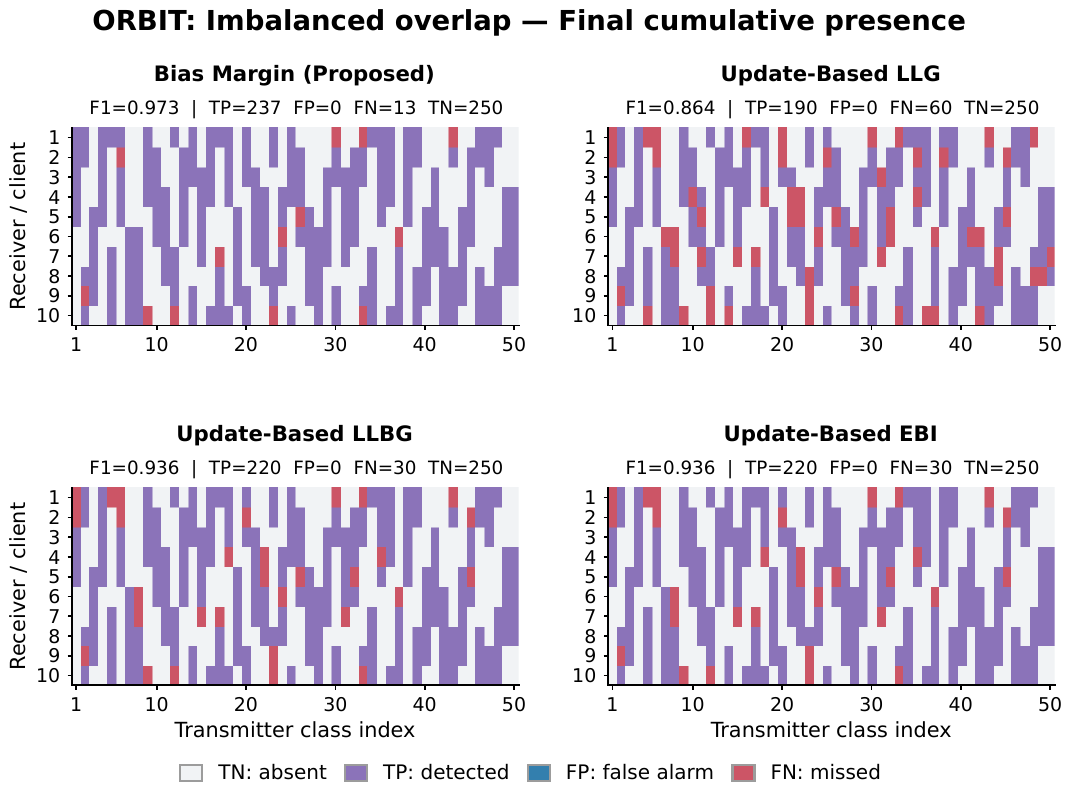}
    \caption{Final cumulative transmitter-presence predictions for class-imbalanced ORBIT. The four panels compare Bias Margin with update-based LLG, LLBG, and EBI.}
    \label{fig:orbit_baselines}
\end{figure}

\begin{figure}[t]
    \centering
    \includegraphics[
        width=\columnwidth,
        height=0.30\textheight,
        keepaspectratio
    ]{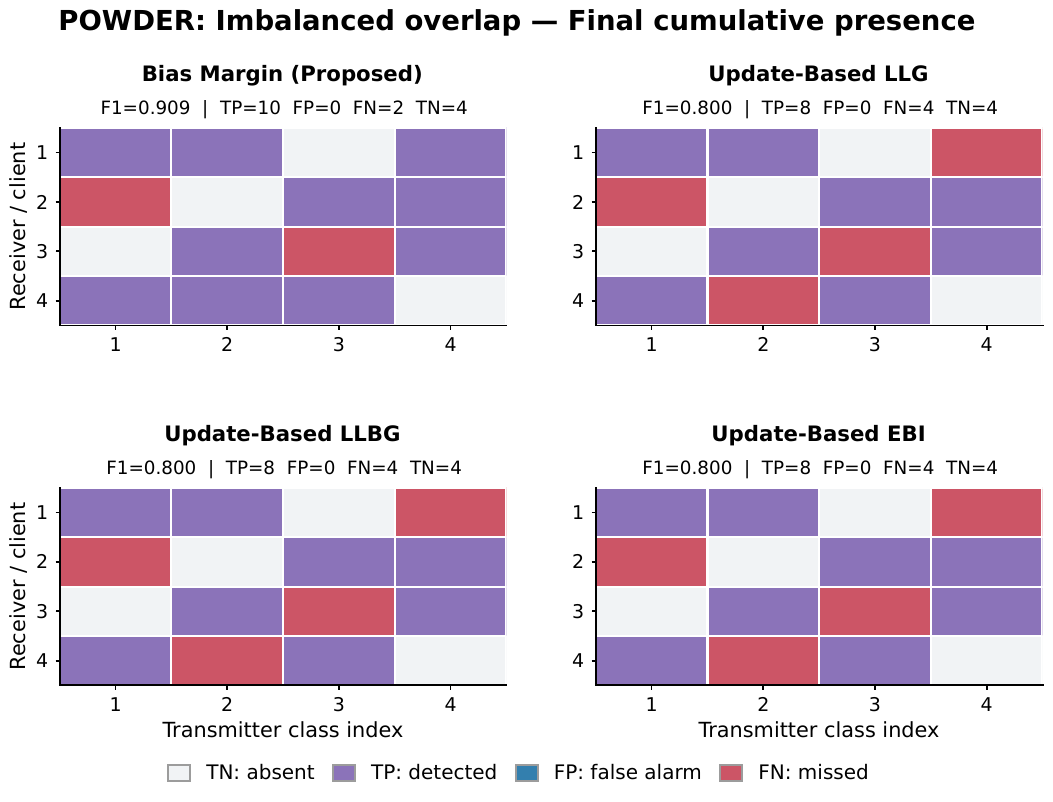}
    \caption{Final cumulative transmitter-presence predictions for class-imbalanced POWDER. The four panels compare Bias Margin with update-based LLG, LLBG, and EBI.}
    \label{fig:powder_baselines}
\end{figure}

\textbf{Performance Compared with Baseline Methods:} Under class imbalance, the higher cumulative F1-scores achieved by Bias Margin come from detecting more present transmitters without incorrectly identifying absent transmitters as present. Figs.~\ref{fig:orbit_baselines} and \ref{fig:powder_baselines} show the results for Bias Margin, LLG, LLBG, and EBI. Each row represents a receiver and each column represents a transmitter class. White cells indicate true negative (TN) detections (i.e., transmitters that were correctly classified as not present), purple cells indicate true positive (TP) detections (i.e., transmitters that were correctly classified as present), blue cells indicate false positive (FP) detections (i.e., transmitters that were incorrectly classified as present), and red cells indicate false negatives (FN) detections (i.e., transmitters that were incorrectly classified as not present). 

For ORBIT, Bias Margin correctly detects 237 of 250 present transmitter-receiver relationships and all 250 absent relationships. Update-based LLG detects 190 present relationships and misses 60, while LLBG and EBI each detect 220 present relationships and miss 30. Thus, Bias Margin recovers 47 more transmitter-receiver relationships than LLG and 17 more than LLBG and EBI. This shows that our proposed method can uncover transmitter-presence information that remains undetected by the three baselines, even after observing the same number of communication rounds. 

A similar improvement is observed in POWDER, despite the smaller number of transmitters and receivers. Bias Margin detects 10 of the 12 present relationships and misses two, giving an F1-score of 0.909. In contrast, all three baselines detect eight present relationships and miss four, with an F1-score of 0.800. Furthermore, none of the methods produce false positives in these settings, indicating that the difference in performance comes from their ability to detect present transmitters rather than distinguish absent transmitters. These results show that the advantage of Bias Margin under class imbalance is observed across both RFF datasets. LLBG and EBI also have matching reported results in all six configurations. We report them separately because they use different reconstruction procedures, although these procedures do not result in different detection performance under the current training setup.

\begin{figure}[t]
    \centering
    \includegraphics[
        width=\columnwidth,
        height=0.5\textheight,
        keepaspectratio
    ]{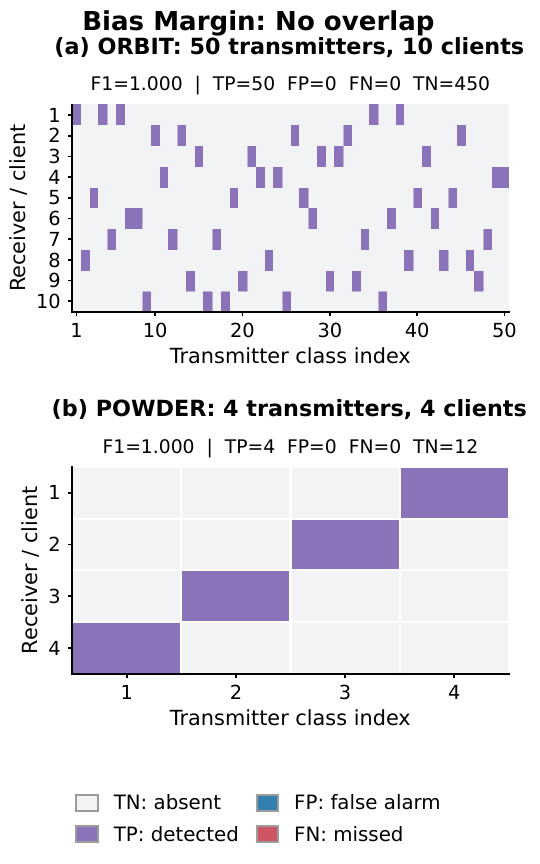}
    \caption{Final cumulative transmitter-presence results from Bias Margin under no-overlap conditions: (a) ORBIT with 50 transmitters and ten receivers and (b) POWDER with four transmitters and four receivers.}
    \label{fig:proposed_no_overlap}
\end{figure}

\textbf{Impact of Transmitter Overlap and Class Imbalance:} We next show that transmitter overlap alone does not prevent the eavesdropper from recovering transmitter-presence information. Fig.~\ref{fig:proposed_no_overlap} shows the no-overlap experiments, where every transmitter is assigned to only one receiver. Bias Margin correctly identifies all 50 present and 450 absent relationships in ORBIT and all four present and twelve absent relationships in POWDER. The final F1-score is 1.000 for both datasets. 

\begin{figure}[t]
    \centering
    \includegraphics[
        width=\columnwidth,
        height=0.5\textheight,
        keepaspectratio
    ]{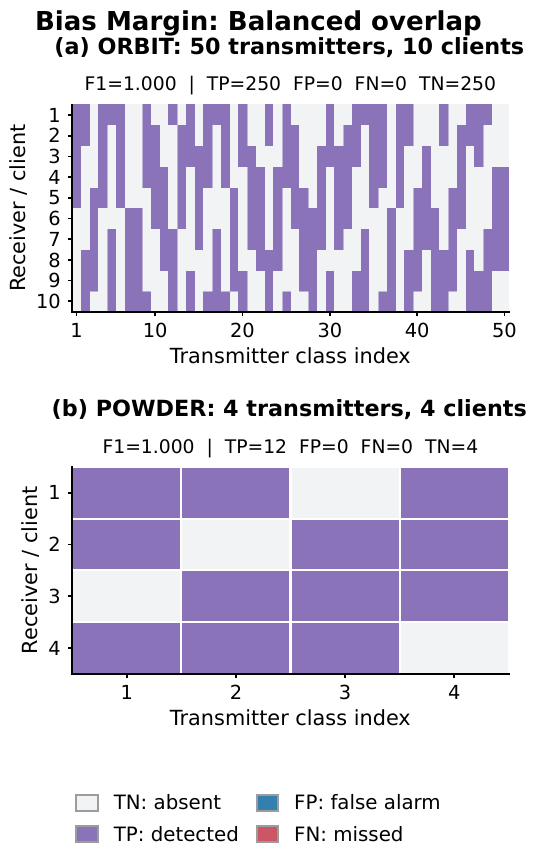}
    \caption{Final cumulative transmitter-presence results from Bias Margin under balanced overlapping conditions: (a) ORBIT with class repeats of five and (b) POWDER with class repeats of three.}
    \label{fig:proposed_balanced_overlap}
\end{figure}

Even when the same transmitters are serviced by multiple receivers, the eavesdropper is still able to determine which transmitters are present at each individual receiver under balanced conditions. Fig.~\ref{fig:proposed_balanced_overlap} shows the balanced overlapping experiments, where each ORBIT transmitter appears at five receivers and each POWDER transmitter appears at three receivers. In ORBIT, this gives 250 present and 250 absent transmitter-receiver relationships. For POWDER, it gives twelve present and four absent relationships. Bias Margin correctly identifies every relationship in both datasets by the final communication round, giving an F1-score of 1.000. All three baselines also reach a final F1-score of 1.000 under these balanced conditions. Therefore, increasing the overlap between receivers does not reduce the amount of transmitter-presence information that can ultimately be recovered under the considered balanced configurations. 

\begin{figure}[t]
    \centering
    \includegraphics[
        width=\columnwidth,
        height=0.5\textheight,
        keepaspectratio
    ]{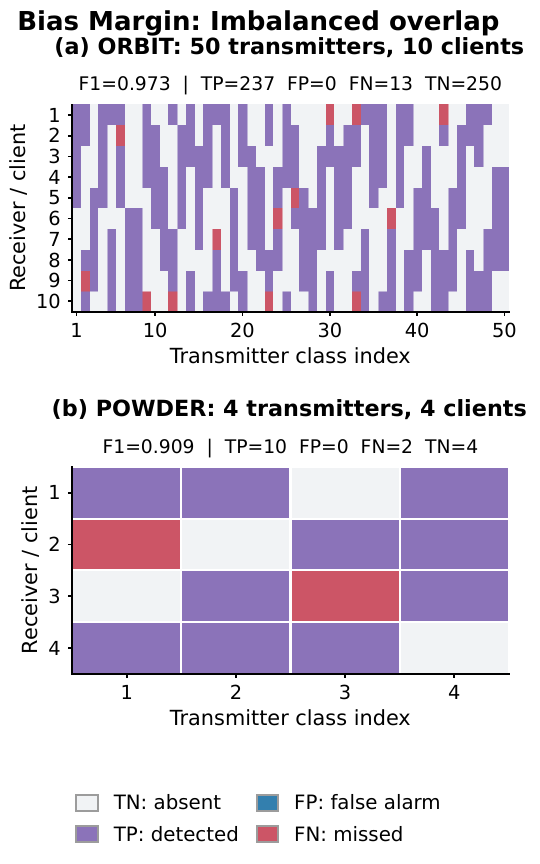}
    \caption{Final cumulative transmitter-presence results from Bias Margin under class-imbalanced overlapping conditions with Dirichlet $\alpha=1.0$: (a) ORBIT and (b) POWDER.}
    \label{fig:proposed_imbalanced_overlap}
\end{figure}

Unlike transmitter overlap alone, introducing class imbalance reduces the amount of transmitter-presence information that the eavesdropper can recover. When class imbalance is introduced, the transmitter assignments remain the same, but the recordings are distributed unevenly among the assigned receivers. Fig.~\ref{fig:proposed_imbalanced_overlap} shows that the F1-score of Bias Margin decreases from 1.000 in the balanced overlapping experiments to 0.973 for ORBIT and 0.909 for POWDER. Since the transmitter assignments are unchanged between the balanced and class-imbalanced overlapping experiments, these results suggest that the distribution of labels at each receiver, rather than transmitter overlap alone, contributes to the difficulty of recovering transmitter-presence information. 

\begin{figure}[t]
    \centering
    \includegraphics[
        width=\columnwidth,
    ]{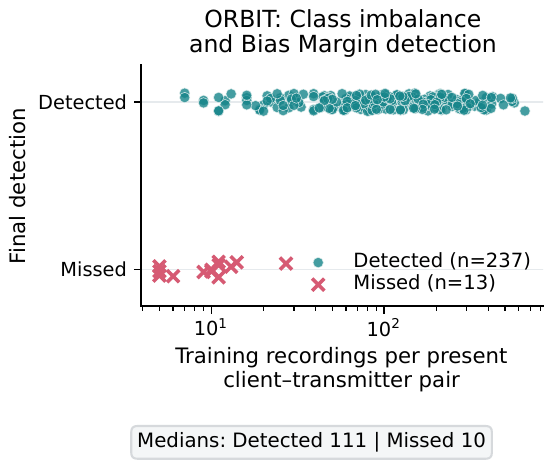}
    \caption{Number of training recordings per present receiver--transmitter pair and final Bias Margin detection in class-imbalanced ORBIT. Median counts are 111 for detected relationships and ten for missed relationships.}
    \label{fig:samples_detection}
\end{figure}

\textbf{Impact of the Number of Recordings per Transmitter:} To understand why class imbalance reduces transmitter-presence detection, we examine whether the number of recordings available for a transmitter at an individual receiver affects its likelihood of being detected. Fig.~\ref{fig:samples_detection} shows the sample counts for detected and missed relationships in class-imbalanced ORBIT. The 237 correctly detected relationships have a median of 111 recordings, while the 13 missed relationships have a median of ten recordings. Since local training uses randomly selected mini-batches, transmitters with fewer recordings are less likely to appear often during training. This gives them fewer opportunities to produce bias changes that can be detected. However, some transmitters with relatively few recordings are still detected, so the sample count alone does not determine the outcome. These results suggest that transmitter-presence leakage is affected not only by whether a transmitter is present at a receiver, but also by how frequently its recordings are represented during local training. 

Overall, our results show that transmitter-presence information can be recovered early in federated RFF training and that observing additional communication rounds allows the eavesdropper to recover more information. Transmitter overlap alone does not prevent this leakage, while class imbalance makes some transmitter-receiver relationships more difficult to detect. Under these more challenging class-imbalanced conditions, Bias Margin recovered more transmitter-presence information than the three update-based baselines. No false positives are observed in the six experiments, although the adaptive threshold is not guaranteed to avoid them under other conditions. These findings reveal that keeping RF signals at individual receivers does not necessarily keep the identities of the transmitters represented in their datasets private. 


\section{Conclusion} \label{sec:conclusion}
In this paper, we investigated how an eavesdropper can recover transmitter-presence information from the model updates exchanged during FL-based RFF. Our proposed method analyzes the output-layer biases of each client's locally trained classifier against those of the global model. It then uses an adaptive threshold calculated from the separation between negative bias changes to determine which transmitters are present at individual receivers. Our framework reveals that a passive eavesdropper can determine which transmitters are present at individual receivers without accessing their original RF recordings. 
We evaluated our method using the ORBIT and POWDER datasets under different transmitter distributions and demonstrated its efficacy in comparison to other FL-based data leakage frameworks. We showed that our method is able to recover transmitter information from the first communication round and that it is possible to avoid false positive detections altogether. 
These results show that although FL allows receivers to keep their RF recordings private, the model updates exchanged during training can still reveal information about which transmitters each receiver has observed. We encourage future avenues of research based on FL-based RFF to develop approaches that prevent this type of data leakage to passive eavesdroppers. Secure aggregation and differential privacy are potential directions \cite{bonawitz2017secure, mcmahan2018dp}, although label leakage has been demonstrated against secure aggregation under an active-server threat model \cite{wang2024breaking}. Thus, future work should investigate methods beyond merely obfuscating model parameters during transmission.

\bibliographystyle{ieeetr}
\bibliography{bibliography}

@INPROCEEDINGS{oracle,
  author={Sankhe, Kunal and Belgiovine, Mauro and Zhou, Fan and Riyaz, Shamnaz and Ioannidis, Stratis and Chowdhury, Kaushik},
  booktitle={IEEE INFOCOM}, 
  title={ORACLE: Optimized Radio clAssification through Convolutional neuraL nEtworks}, 
  year={2019},
  volume={},
  number={},
  pages={370-378},
  doi={10.1109/INFOCOM.2019.8737463}}

@ARTICLE{dl_rff,
  author={Jian, Tong and Rendon, Bruno Costa and Ojuba, Emmanuel and Soltani, Nasim and Wang, Zifeng and Sankhe, Kunal and Gritsenko, Andrey and Dy, Jennifer and Chowdhury, Kaushik and Ioannidis, Stratis},
  journal={IEEE Internet of Things Magazine}, 
  title={Deep Learning for RF Fingerprinting: A Massive Experimental Study}, 
  year={2020},
  volume={3},
  number={1},
  pages={50-57},
  doi={10.1109/IOTM.0001.1900065}}

@InProceedings{fedavg,
  title = 	 {{Communication-Efficient Learning of Deep Networks from Decentralized Data}},
  author = 	 {McMahan, Brendan and Moore, Eider and Ramage, Daniel and Hampson, Seth and Arcas, Blaise Aguera y},
  booktitle = 	 {Proceedings of the 20th International Conference on Artificial Intelligence and Statistics},
  pages = 	 {1273--1282},
  year = 	 {2017},
  volume = 	 {54},
  month = 	 {Apr.},
  url = 	 {https://proceedings.mlr.press/v54/mcmahan17a.html}
}

@ARTICLE{flame,
  author={Borazjani, Kasra and Kianfar, Kiarash and Hosseinalipour, Seyyedali and Sahay, Rajeev},
  journal={IEEE Internet of Things Journal}, 
  title={FLAME: A Federated Learning Approach for Multimodal RF Fingerprinting}, 
  year={2026},
  volume={13},
  number={17},
  pages={40869-40889},
  doi={10.1109/JIOT.2026.3710099}}

@ARTICLE{RFF_FL,
  author={Gul, Faiza and Zhou, Xiangyun and Barnard, Amanda S. and Durrani, Salman},
  journal={IEEE Transactions on Machine Learning in Communications and Networking}, 
  title={Receiver-Agnostic Radio Frequency Fingerprint Identification via Federated Learning}, 
  year={2026},
  volume={4},
  number={},
  pages={473-490},
  doi={10.1109/TMLCN.2026.3661912}}

@ARTICLE{attacks_DL_RFF,
  author={Ma, Jie and Zhang, Junqing and Shen, Guanxiong and Marshall, Alan and Chang, Chip-Hong},
  journal={IEEE Transactions on Mobile Computing}, 
  title={Adversarial Attacks Against Deep Learning-Based Radio Frequency Fingerprint Identification}, 
  year={2026},
  volume={25},
  number={6},
  pages={7831-7844},
  doi={10.1109/TMC.2025.3646257}}

@INPROCEEDINGS{leakage_collabrative_learning,
  author={Melis, Luca and Song, Congzheng and De Cristofaro, Emiliano and Shmatikov, Vitaly},
  booktitle={2019 IEEE Symposium on Security and Privacy (SP)}, 
  title={Exploiting Unintended Feature Leakage in Collaborative Learning}, 
  year={2019},
  volume={},
  number={},
  pages={691-706},
  doi={10.1109/SP.2019.00029}}

@inproceedings{harmful_bias,
author = {Gat, Nadav and Sharif, Mahmood},
title = {Harmful Bias: A General Label-Leakage Attack on Federated Learning from Bias Gradients},
year = {2024},
isbn = {9798400712289},
url = {https://doi.org/10.1145/3689932.3694768},
doi = {10.1145/3689932.3694768},
booktitle = {Proceedings of the 2024 Workshop on Artificial Intelligence and Security},
pages = {31–41},
numpages = {11},
location = {Salt Lake City, UT, USA}
}

@article{deepleakagegradients,
  title={Deep leakage from gradients},
  author={Zhu, Ligeng and Liu, Zhijian and Han, Song},
  journal={Advances in neural information processing systems},
  volume={32},
  year={2019}
}

@inproceedings{deepradioid,
author = {Restuccia, Francesco and D'Oro, Salvatore and Al-Shawabka, Amani and Belgiovine, Mauro and Angioloni, Luca and Ioannidis, Stratis and Chowdhury, Kaushik and Melodia, Tommaso},
title = {DeepRadioID: Real-Time Channel-Resilient Optimization of Deep Learning-based Radio Fingerprinting Algorithms},
year = {2019},
isbn = {9781450367646},
url = {https://doi.org/10.1145/3323679.3326503},
doi = {10.1145/3323679.3326503},
booktitle = {Proceedings of the Twentieth ACM International Symposium on Mobile Ad Hoc Networking and Computing},
pages = {51–60},
numpages = {10},
location = {Catania, Italy}
}

@ARTICLE{mrfe,
  author={Lu, Qian and Yang, Zaikai and Zhang, Hanlin and Chen, Fei and Xian, Hequn},
  journal={IEEE Internet of Things Journal}, 
  title={MRFE: A Deep-Learning-Based Multidimensional Radio Frequency Fingerprinting Enhancement Approach for IoT Device Identification}, 
  year={2024},
  volume={11},
  number={18},
  pages={30442-30454},
  doi={10.1109/JIOT.2024.3414195}}

@inproceedings{federated_mta,
  title={Federated radio frequency fingerprinting with model transfer and adaptation},
  author={Zhang, Chuanting and Dang, Shuping and Zhang, Junqing and Zhang, Haixia and Beach, Mark A},
  booktitle={IEEE INFOCOM Workshops},
  pages={1--6},
  year={2023},
  organization={IEEE}
}

@ARTICLE{shen_federated,
  author={Shen, Guanxiong and Zhang, Junqing and Wang, Xuyu and Mao, Shiwen},
  journal={IEEE Transactions on Information Forensics and Security}, 
  title={Federated Radio Frequency Fingerprint Identification Powered by Unsupervised Contrastive Learning}, 
  year={2024},
  volume={19},
  number={},
  pages={9204-9215},
  doi={10.1109/TIFS.2024.3469820}}

@InProceedings{bhagoji_poisoning,
  title = 	 {Analyzing Federated Learning through an Adversarial Lens},
  author =       {Bhagoji, Arjun Nitin and Chakraborty, Supriyo and Mittal, Prateek and Calo, Seraphin},
  booktitle = 	 {Proceedings of the 36th International Conference on Machine Learning},
  pages = 	 {634--643},
  year = 	 {2019},
  volume = 	 {97},
  month = 	 {Jun.},
  url = 	 {https://proceedings.mlr.press/v97/bhagoji19a.html}
}

@InProceedings{bagdasaryan_backdoor,
  title = 	 {How To Backdoor Federated Learning},
  author =       {Bagdasaryan, Eugene and Veit, Andreas and Hua, Yiqing and Estrin, Deborah and Shmatikov, Vitaly},
  booktitle = 	 {Proceedings of the Twenty Third International Conference on Artificial Intelligence and Statistics},
  pages = 	 {2938--2948},
  year = 	 {2020},
  volume = 	 {108},
  month = 	 {Aug.},
  url = 	 {https://proceedings.mlr.press/v108/bagdasaryan20a.html}
}

@inproceedings{krum,
author = {Blanchard, Peva and El Mhamdi, El Mahdi and Guerraoui, Rachid and Stainer, Julien},
title = {Machine learning with adversaries: byzantine tolerant gradient descent},
year = {2017},
isbn = {9781510860964},
booktitle = {Proceedings of the 31st International Conference on Neural Information Processing Systems},
pages = {118–128},
numpages = {11},
location = {Long Beach, California, USA},
}

@InProceedings{yin_median,
  title = 	 {{B}yzantine-Robust Distributed Learning: Towards Optimal Statistical Rates},
  author =       {Yin, Dong and Chen, Yudong and Kannan, Ramchandran and Bartlett, Peter},
  booktitle = 	 {Proceedings of the 35th International Conference on Machine Learning},
  pages = 	 {5650--5659},
  year = 	 {2018},
  volume = 	 {80},
  month = 	 {Jul.},
  url = 	 {https://proceedings.mlr.press/v80/yin18a.html}
  }

@article{robust_aggregation,
   title={Robust Aggregation for Federated Learning},
   volume={70},
   ISSN={1941-0476},
   url={http://dx.doi.org/10.1109/TSP.2022.3153135},
   DOI={10.1109/tsp.2022.3153135},
   journal={IEEE Transactions on Signal Processing},
   publisher={Institute of Electrical and Electronics Engineers (IEEE)},
   author={Pillutla, Krishna and Kakade, Sham M. and Harchaoui, Zaid},
   year={2022},
   pages={1142–1154} }

@inproceedings{fltrust,
  title={FLTrust: Byzantine-robust Federated Learning via Trust Bootstrapping},
  author={Cao, Xiaoyu and Fang, Minghong and Liu, Jia and Gong, Neil},
  booktitle={Proceedings of NDSS},
  year={2021}
}

@article{idlg,
  title={idlg: Improved deep leakage from gradients},
  author={Zhao, Bo and Mopuri, Konda Reddy and Bilen, Hakan},
  journal={arXiv preprint arXiv:2001.02610},
  year={2020}
}

@article{llg,
  title={User-Level Label Leakage from Gradients in Federated Learning},
  author={Wainakh, Aidmar and Ventola, Fabrizio and M{\"u}{\ss}ig, Till and Keim, Jens and Cordero, Carlos Garcia and Zimmer, Ephraim and Grube, Tim and Kersting, Kristian and M{\"u}hlh{\"a}user, Max},
  journal={Proceedings on Privacy Enhancing Technologies},
  year={2022}
}

@ARTICLE{orbit,
  author={Hanna, Samer and Karunaratne, Samurdhi and Cabric, Danijela},
  journal={IEEE Transactions on Cognitive Communications and Networking}, 
  title={Open Set Wireless Transmitter Authorization: Deep Learning Approaches and Dataset Considerations}, 
  year={2021},
  volume={7},
  number={1},
  pages={59-72},
  doi={10.1109/TCCN.2020.3043332}}

@inproceedings{powder,  
    title={Trust in 5G Open RANs through Machine Learning: RF Fingerprinting on the POWDER PAWR Platform},  
    author={Reus-Muns, Guillem and Jaisinghani, Dhertya and Sankhe, Kunal and Chowdhury, Kaushik},  
    booktitle={IEEE Globecom 2020-IEEE Global Communications Conference},  
    year={2020},  
    organization={IEEE}
}

@ARTICLE{rff_feature_alignment,
  author={Wang, Yuteng and Cai, Zhenxin and Tang, Tiantian and Ohtsuki, Tomoaki and Gui, Guan},
  journal={IEEE Transactions on Information Forensics and Security}, 
  title={Toward Robust Radio Frequency Fingerprint Identification: A Federated Learning Framework With Feature Alignment}, 
  year={2026},
  volume={21},
  number={},
  pages={2641-2651},
  doi={10.1109/TIFS.2026.3671107}}

@inproceedings{kingma2015adam,
  title={Adam: A method for stochastic optimization},
  author={Kingma, DP and Ba, JL},
  booktitle={3rd International Conference on Learning Representations, ICLR 2015-Conference Track Proceedings},
  year={2015}
}

@inproceedings {fang2020local,
author = {Minghong Fang and Xiaoyu Cao and Jinyuan Jia and Neil Gong},
title = {Local Model Poisoning Attacks to {Byzantine-Robust} Federated Learning},
booktitle = {29th USENIX Security Symposium (USENIX Security 20)},
year = {2020},
isbn = {978-1-939133-17-5},
pages = {1605--1622},
url = {https://www.usenix.org/conference/usenixsecurity20/presentation/fang},
month = aug
}

@inproceedings{tolpegin2020data,
  title={Data poisoning attacks against federated learning systems},
  author={Tolpegin, Vale and Truex, Stacey and Gursoy, Mehmet Emre and Liu, Ling},
  booktitle={European symposium on research in computer security},
  pages={480--501},
  year={2020},
  organization={Springer}
}

@inproceedings{xie2020dba,
  title     = {{DBA: Distributed Backdoor Attacks Against Federated Learning}},
  author    = {Xie, Chulin and Huang, Keli and Chen, Pin-Yu and Li, Bo},
  booktitle = {International Conference on Learning Representations},
  year      = {2020},
  url       = {https://mlanthology.org/iclr/2020/xie2020iclr-dba/}
}

@inproceedings{shejwalkar2021manipulating,
  title={Manipulating the Byzantine: Optimizing Model Poisoning Attacks and Defenses for Federated Learning},
  author={Shejwalkar, Virat and Houmansadr, Amir},
  booktitle={Proceedings of the Network and Distributed System Security Symposium (NDSS)},
  year={2021}
}

@InProceedings{zhang2022neurotoxin,
  title = 	 {Neurotoxin: Durable Backdoors in Federated Learning},
  author =       {Zhang, Zhengming and Panda, Ashwinee and Song, Linyue and Yang, Yaoqing and Mahoney, Michael and Mittal, Prateek and Kannan, Ramchandran and Gonzalez, Joseph},
  booktitle = 	 {Proceedings of the 39th International Conference on Machine Learning},
  pages = 	 {26429--26446},
  year = 	 {2022},
  volume = 	 {162},
  month = 	 {Jul.},
  url = 	 {https://proceedings.mlr.press/v162/zhang22w.html},
}

@article{rff_survey_jagannath2022,
  title={A comprehensive survey on radio frequency (RF) fingerprinting: Traditional approaches, deep learning, and open challenges},
  author={Jagannath, Anu and Jagannath, Jithin and Kumar, Prem Sagar Pattanshetty Vasanth},
  journal={Computer Networks},
  volume={219},
  pages={109455},
  year={2022},
  publisher={Elsevier}
}

@ARTICLE{riyaz2018radio,
  author={Riyaz, Shamnaz and Sankhe, Kunal and Ioannidis, Stratis and Chowdhury, Kaushik},
  journal={IEEE Communications Magazine}, 
  title={Deep Learning Convolutional Neural Networks for Radio Identification}, 
  year={2018},
  volume={56},
  number={9},
  pages={146-152},
  doi={10.1109/MCOM.2018.1800153}}

@ARTICLE{shen2021lora,
  author={Shen, Guanxiong and Zhang, Junqing and Marshall, Alan and Peng, Linning and Wang, Xianbin},
  journal={IEEE Journal on Selected Areas in Communications}, 
  title={Radio Frequency Fingerprint Identification for LoRa Using Deep Learning}, 
  year={2021},
  volume={39},
  number={8},
  pages={2604-2616},
  doi={10.1109/JSAC.2021.3087250}}

@inproceedings{alshawabka2020exposing,
author={Al-Shawabka, Amani and Restuccia, Francesco and D'Oro, Salvatore and Jian, Tong and Rendon, Bruno Costa and Soltani, Nasim and Dy, Jennifer and Ioannidis, Stratis and Chowdhury, Kaushik and Melodia, Tommaso},
title={Exposing the Fingerprint: Dissecting the Impact of the Wireless Channel on Radio Fingerprinting},
booktitle={IEEE INFOCOM},
year={2020},
doi={10.1109/INFOCOM41043.2020.9155259}
}

@inproceedings{shi2022fedrfid,
author={Shi, Jibo and Zhang, Han and Wang, Sen and Ge, Bin and Mao, Shiwen and Lin, Yun},
title={{FedRFID}: Federated Learning for Radio Frequency Fingerprint Identification of {WiFi} Signals},
booktitle={2022 IEEE Global Communications Conference (GLOBECOM)},
year={2022},
doi={10.1109/GLOBECOM48099.2022.10001439}
}

@inproceedings{wu2021federatedrff,
author={Wu, Weiwei and Hu, Su and Gao, Yuan and Cao, Jiang},
title={Federated Learning Based Distributed Algorithms for {RF} Fingerprinting Extraction and Identification of {IoT} Devices},
booktitle={Artificial Intelligence for Communications and Networks (AICON)},
publisher={Springer},
year={2021},
doi={10.1007/978-3-030-90196-7_1}
}

@article{kairouz2021advances,
author={Kairouz, Peter and McMahan, H. Brendan and others},
title={Advances and Open Problems in Federated Learning},
journal={Foundations and Trends in Machine Learning},
year={2021},
volume={14},
number={1--2},
pages={1--210},
doi={10.1561/2200000083}
}

@ARTICLE{li2020flchallenges,
  author={Li, Tian and Sahu, Anit Kumar and Talwalkar, Ameet and Smith, Virginia},
  journal={IEEE Signal Processing Magazine}, 
  title={Federated Learning: Challenges, Methods, and Future Directions}, 
  year={2020},
  volume={37},
  number={3},
  pages={50-60},
  doi={10.1109/MSP.2020.2975749}}

@inproceedings{geiping2020inverting,
author={Geiping, Jonas and Bauermeister, Hartmut and Dröge, Hannah and Moeller, Michael},
title={Inverting Gradients -- How Easy Is It to Break Privacy in Federated Learning?},
booktitle={Advances in Neural Information Processing Systems},
year={2020},
volume={33},
url={https://arxiv.org/abs/2003.14053}
}

@inproceedings{yin2021gradinversion,
author={Yin, Hongxu and Mallya, Arun and Vahdat, Arash and Alvarez, Jose M. and Kautz, Jan and Molchanov, Pavlo},
title={See Through Gradients: Image Batch Recovery via {GradInversion}},
booktitle={IEEE/CVF Conference on Computer Vision and Pattern Recognition (CVPR)},
year={2021},
doi={10.1109/CVPR46437.2021.01607}
}

@article{dimitrov2022fedavgleakage,
author={Dimitrov, Dimitar Iliev and Balunović, Mislav and Konstantinov, Nikola and Vechev, Martin},
title={Data Leakage in Federated Averaging},
journal={Transactions on Machine Learning Research},
year={2022},
url={https://arxiv.org/abs/2206.12395}
}

@inproceedings{chen2024rlu,
author={Chen, Huancheng and Vikalo, Haris},
title={Recovering Labels from Local Updates in Federated Learning},
booktitle={Proceedings of the 41st International Conference on Machine Learning},
year={2024},
volume={235},
pages={7346--7372},
url={https://proceedings.mlr.press/v235/chen24an.html}
}

@article{gu2023ldia,
author={Gu, Yuhao and Bai, Yuebin},
title={{LDIA}: Label Distribution Inference Attack Against Federated Learning in Edge Computing},
journal={Journal of Information Security and Applications},
year={2023},
volume={74},
pages={103475},
doi={10.1016/j.jisa.2023.103475}
}

@inproceedings{wang2024breaking,
author={Wang, Zhibo and Chang, Zhiwei and Hu, Jiahui and Pang, Xiaoyi and Du, Jiacheng and Chen, Yongle and Ren, Kui},
title={Breaking Secure Aggregation: Label Leakage from Aggregated Gradients in Federated Learning},
booktitle={IEEE INFOCOM},
year={2024},
url={https://ieeexplore.ieee.org/document/10621090/}
}

@INPROCEEDINGS{nasr2019privacy,
  author={Nasr, Milad and Shokri, Reza and Houmansadr, Amir},
  booktitle={2019 IEEE Symposium on Security and Privacy (SP)}, 
  title={Comprehensive Privacy Analysis of Deep Learning: Passive and Active White-box Inference Attacks against Centralized and Federated Learning}, 
  year={2019},
  volume={},
  number={},
  pages={739-753},
  doi={10.1109/SP.2019.00065}}

@inproceedings{bonawitz2017secure,
author={Bonawitz, Keith and Ivanov, Vladimir and Kreuter, Ben and Marcedone, Antonio and McMahan, H. Brendan and Patel, Sarvar and Ramage, Daniel and Segal, Aaron and Seth, Karn},
title={Practical Secure Aggregation for Privacy-Preserving Machine Learning},
booktitle={Proceedings of the 2017 ACM SIGSAC Conference on Computer and Communications Security},
year={2017},
pages={1175--1191},
doi={10.1145/3133956.3133982}
}

@inproceedings{mcmahan2018dp,
author={McMahan, H. Brendan and Ramage, Daniel and Talwar, Kunal and Zhang, Li},
title={Learning Differentially Private Recurrent Language Models},
booktitle={International Conference on Learning Representations (ICLR)},
year={2018},
url={https://arxiv.org/abs/1710.06963}
}

@ARTICLE{covertness,
  author={Yuan, Andrew and Sahay, Rajeev},
  journal={IEEE Transactions on Reliability}, 
  title={Robust Eavesdropping in the Presence of Adversarial Communications for RF Fingerprinting}, 
  year={2026},
  volume={75},
  number={},
  pages={3479-3493},
  doi={10.1109/TR.2026.3734041}}

\end{document}